\documentclass[11pt]{article}

\usepackage[margin=1in]{geometry}
\usepackage[T1]{fontenc}
\usepackage{lmodern}
\usepackage{amsmath,amssymb,amsthm}
\usepackage[nopatch=footnote]{microtype}
\usepackage{booktabs}
\usepackage{xcolor}
\usepackage[round]{natbib}
\usepackage[colorlinks=true,linkcolor=blue!70!black,citecolor=blue!70!black,urlcolor=blue!70!black]{hyperref}

\newtheoremstyle{airy}%
  {10pt plus 2pt minus 2pt}
  {10pt plus 2pt minus 2pt}
  {\itshape}
  {}
  {\bfseries}
  {.}
  {.5em}
  {}
\theoremstyle{airy}
\newtheorem{theorem}{Theorem}
\newtheorem{proposition}{Proposition}

\newcommand{\PP}{\mathbb{P}}
\newcommand{\EE}{\mathbb{E}}
\newcommand{\T}{\top}
\DeclareMathOperator{\var}{var}
\DeclareMathOperator{\cov}{cov}

\newenvironment{keywords}{\par\medskip\noindent\textbf{Keywords:}\ }{\par\bigskip}

\title{How much is lost by conditioning on the number of events?}
\author{Even He\thanks{Email: \texttt{heyiwen5@gmail.com}} \quad and \quad Zaizai Yan\thanks{Email: \texttt{zz.yan@163.com}}\\[4pt]
\small Inner Mongolia University of Technology}
\date{}

\begin{document}
\maketitle

\begin{abstract}
Fisher's exact test, McNemar's test and conditional logistic regression treat the number of events in each stratum as known. Fisher justified this step on the premise that the number supplies no information about the effect. In fact it supplies some, and we give a bound. For any number of people, any covariates and any baseline risk, the share of the information that is lost by conditioning on the number of events is at most the largest risk in the stratum. If the largest and the smallest risk differ by an odds ratio of at most two, the loss is also less than an eighth of what one person contributes on average. The bound quantifies the cost of a long-debated practice in meta-analysis, that of conditioning on the number of events in each study and thereby giving no weight to studies without events. In 48 trials of rosiglitazone, 25 of them without a cardiovascular death, conditioning loses at most 0.14\% of the information at the estimated odds ratio, whatever the baseline risks. Anything more that studies without events seem to contribute comes from assumptions about the baseline risks.
\end{abstract}


\section{Introduction}\label{sec:intro}

\citet[p.~48]{fisher1935} justified his exact test for a $2\times2$ table by blotting out the contents of the table, so that only its margins were left, that is, the sizes of the two groups and the total number of events. If it is admitted that the margins `supply no information on the point at issue', they can be treated as known. But the number of events does supply some information. How much it supplies has been discussed ever since \citep{plackett1977,yates1984}, and \citet{choi2015} still called it an open question.

McNemar's test and conditional logistic regression take the same step in every stratum, be it a matched pair, a family, a hospital or a study in a meta-analysis, so that the unknown baseline risk of the stratum disappears from the calculation. Strata without events then have no weight, and they have none in the estimator of \citet{mantel1959} either. Of 48 trials of rosiglitazone \citep{nissen2007,tian2009}, 25 had no cardiovascular death, so that 9373 of the 29\,818 patients do not count in such an analysis.

Whether this is justified has been debated for almost twenty years. The Cochrane Handbook describes the exclusion of studies without events as standard practice \citep[\S~10.4.4.2]{deeks2026}. \citet{kuss2015} wrote that methods which ignore them should no longer be used, \citet{xie2018} concluded that they cannot be left out, and \citet{chen2026} described the problem as unresolved. Theorem~\ref{thm:main} below shows that the exclusion is justified as long as nothing is assumed about the baseline risks.

Consider a stratum of $n$ people with independent outcomes $y_1,\ldots,y_n$, where $y_i=1$ if person $i$ has an event and $y_i=0$ otherwise. The risks $p_i=\PP(y_i=1)$ satisfy
\begin{equation}\label{eq:model}
 \log\left(\frac{p_i}{1-p_i}\right)=\alpha+x_i^\T\beta\qquad(i=1,\ldots,n).
\end{equation}
The vector $x_i$ contains the treatment and any other covariates, the effect $\beta$ is the same in all strata, and $\alpha$ is an unknown constant that may differ between strata. In a $2\times2$ table, $x_i$ is one in the treated group and zero in the control group, and $\beta$ is the log odds ratio.

Let $T=y_1+\cdots+y_n$ be the number of events, let $V_i=p_i(1-p_i)$, and let $W=V_1+\cdots+V_n=\var(T)$. When $\alpha$ is unknown, the efficient Fisher information about $\beta$ in the stratum is
\begin{equation}\label{eq:J}
 J=\sum_{i=1}^n V_i(x_i-\bar x)(x_i-\bar x)^\T,\qquad \bar x=W^{-1}\sum_{i=1}^n V_i x_i.
\end{equation}
The inverse of the sum of $J$ over all strata is the Cram\'er--Rao bound for unbiased estimators of $\beta$. Given $T$, the distribution of the outcomes is free of $\alpha$, and the information that remains is
\begin{equation}\label{eq:I}
 I=\EE\Biggl\{\cov\Biggl(\sum_{i=1}^n x_i y_i\Biggm| T\Biggr)\Biggr\}.
\end{equation}
The difference $J-I$ is the information about $\beta$ in the number of events itself (\citealp[Theorem~3.1]{bhapkar1989}; \citealp{zhu1994}). The share of the information that is lost by conditioning on $T$ is $1-I/J$ if $\beta$ is a scalar, and in general
\[
 \sup_{a:\,a^\T J a>0}\frac{a^\T(J-I)a}{a^\T J a}.
\]

\begin{theorem}\label{thm:main}
Let $\Delta=\max_i p_i-\min_i p_i$. The share of the information that is lost by conditioning on the number of events is at most
\begin{equation}\label{eq:bound}
 \frac{\Delta^2}{W+\Delta^2},
\end{equation}
with equality if $n=2$. It is therefore at most
\begin{enumerate}
\item[(i)] $\max_i p_i$, the largest of the risks $p_1,\ldots,p_n$;
\item[(ii)] $c/(n+c)$, where $c=(\psi-1)^2/(4\psi)$ and $\psi$ is the odds ratio between the largest and the smallest risk.
\end{enumerate}
\end{theorem}

The theorem needs no further conditions and involves no limit. By~(i), little is lost if all risks are small, which is the situation in which many strata have no events. By~(ii), the loss is less than $c$ times $J/n$, the amount that one person contributes on average. For an odds ratio of two, $c=1/8$, and $c$ exceeds one only for odds ratios above 5.8. A trial with 200 patients and an odds ratio between $1/2$ and 2 loses at most $1/1601$ of its information, whatever the baseline risk and however the patients are divided between the treatments.

The reason can be given in words. For every $\beta$ there is a value of $\alpha$ that gives the same expected number of events, so that $T$ supplies information about $\beta$ only through the shape of its distribution. If all risks are equal, $T$ is a binomial variable. If they are not, its variance is smaller than that of a binomial variable with the same mean, but for an odds ratio of two by at most 3\%. A single observation of $T$ says little about such a difference.

Two extreme cases were understood before. If there are many small strata, conditioning is the best that can be done without assumptions about the baseline risks. It is optimal among the unbiased estimating equations that do not involve them \citep{godambe1976,bhapkar1989}, and it loses nothing if they come from an unknown distribution with sufficiently many values \citep{lindsay1983}. In a single $2\times2$ table, the share lost tends to zero as both groups grow \citep{liang1984,schervish2025}.

The studies of a meta-analysis lie between the two extremes. The trials of rosiglitazone, for example, have between 49 and 5269 patients. For a given stratum there are numerical examples \citep{zhu1994,eggen2000,chernoff2004}. Those of Chernoff suggest that the information in the margins hardly changes with the sample size, but no bound seems to have been known. Theorem~\ref{thm:main} applies to any number of strata of any size. If both margins of a $2\times2$ table are random, it also leads to the best possible bounds on the loss from conditioning on both.

\section{Consequences}\label{sec:consequences}

In a matched pair $n=2$, and the share lost is equal to~\eqref{eq:bound}. McNemar's test leaves out the pairs in which both people have an event or neither has. For an odds ratio of two this costs at most 5.72\% of the information, whatever the baseline risk, and Theorem~\ref{thm:main}(ii) gives $1/17$, or 5.88\%.

No stratum loses a larger share than the pair formed by the people with the largest and the smallest risk, because further people increase $W$ and leave $\Delta$ unchanged. Larger strata lose much less. For an odds ratio of two, numerical maximization over the baseline risk gives a loss of about 0.32\% with 10 people in each of two groups and about 0.030\% with 100 in each.

Neither (i) nor (ii) can be improved for pairs. The share lost tends to the larger risk if the smaller one tends to zero. Its ratio to~(ii) tends to one if the two risks add up to one and $\psi$ tends to one. Since events and non-events can be interchanged, the share lost is also at most $\max_i(1-p_i)$.

If a larger stratum consists of two groups, there is a lower bound of the same form.

\begin{proposition}\label{prop:rate}
Suppose that the stratum is a $2\times2$ table with groups of $n_0$ and $n_1$ people, and let $w$ be the share of $W$ that comes from one of the groups. The share of the information that is lost by conditioning on the number of events satisfies
\[
 1-\frac{I}{J}\ge 2w(1-w)\,\frac{\Delta^2}{W+\Delta^2}.
\]
For $\psi_n\ge1$, the share lost tends to zero uniformly over all risks with $\psi\le\psi_n$ if and only if $\psi_n=o(n_0n_1)$.
\end{proposition}

If both groups contribute equally to $W$, the loss is therefore at least half of the bound~\eqref{eq:bound}. With 100 people in each group and risks of 10\% and 20\%, for example, the share lost is 0.0185\%, and $2w(1-w)$ times the bound is 0.0184\%. If the two risks are fixed and distinct and the groups grow in proportion, the loss is of exact order $1/n$, so that the order in~(ii) cannot be improved. The information $J-I$ in the number of events then does not tend to zero, and by~\eqref{eq:bound} it is less than $\Delta^2/4$ for groups of any size, in agreement with the examples of \citet{chernoff2004}.

For two groups of equal size, the condition in Proposition~\ref{prop:rate} is $\psi_n=o(n^2)$. With 100 people in each group and an odds ratio of 100, numerical maximization over the baseline risk gives a loss of about 2.0\%. The proofs of Propositions~\ref{prop:rate} and~\ref{prop:margins} are in Appendix~\ref{app:proofs}.

If $\beta=0$, all risks in a stratum are equal and nothing is lost (\citealp[Example~6.4]{lindsay1983}; \citealp[Example~2]{zhu1994}). Fisher's premise is therefore correct under the null hypothesis that he tested. His test is conservative for another reason, the discreteness of the conditional distribution \citep{choi2015}.

With several strata, $I$ and $J$ are summed over the strata. The share lost in all strata together is at most the largest of their shares, and (ii) holds with $n$ equal to the size of the smallest stratum and $\psi$ equal to the largest odds ratio within a stratum. The asymptotic covariance matrix of the conditional maximum likelihood estimator \citep{andersen1970} is therefore at most $1+c/n$ times the Cram\'er--Rao bound in the positive semidefinite order.

So far the baseline risks were constants. Often they are regarded as random. The following proposition shows that the theorem then remains true if nothing is assumed about their distribution.

\begin{proposition}\label{prop:random}
Suppose that the values of $\alpha$ in different strata are independent draws from unknown distributions, which may depend on the covariates. The semiparametric information matrix $I_{\mathrm{eff}}$ about $\beta$ in a stratum satisfies
\[
 \EE(I)\preceq I_{\mathrm{eff}}\preceq \EE(J)
\]
in the positive semidefinite order, where expectations are over $\alpha$. The share of the information lost by conditioning on the number of events is at most the supremum of~\eqref{eq:bound} over the support of $\alpha$, and hence at most~{\rm(ii)}.
\end{proposition}

\begin{proof}
Let $F$ denote the unknown distribution of $\alpha$ given the covariates, and fix any vector $a$.

\medskip
\noindent\emph{Lower bound.} Because the joint probability mass function of $y=(y_1,\ldots,y_n)$ factors as $p_{\beta,F}(y)=p_\beta(y\mid T)\,p_{\beta,F}(T)$ with $p_\beta(y\mid T)$ free of $F$, the score of any regular one-dimensional parametric submodel $\tau\mapsto(\beta+\tau a,F_\tau)$ at $\tau=0$ decomposes as $S_{\mathrm{cond}}(y)+S_{\mathrm{marg}}(T)$, where
\[
 S_{\mathrm{cond}}(y)=a^\T\Biggl\{\sum_{i=1}^n x_i y_i-\EE_\beta\Biggl(\sum_{i=1}^n x_i y_i\Biggm| T\Biggr)\Biggr\}
\]
satisfies $\EE_\beta\{S_{\mathrm{cond}}(y)\mid T\}=0$ and is therefore orthogonal to $S_{\mathrm{marg}}(T)$. Consequently, the Fisher information of every such submodel is at least
\[
 \var\{S_{\mathrm{cond}}(y)\}
 =\EE_F\Biggl\{\var_\beta\Biggl(a^\T\sum_{i=1}^n x_i y_i\Biggm| T\Biggr)\Biggr\}
 =a^\T\EE(I)a,
\]
and taking the infimum over submodels yields $a^\T I_{\mathrm{eff}} a\ge a^\T\EE(I)a$.

\medskip
\noindent\emph{Upper bound.} Let $\bar x(\alpha)$ be the mean in~\eqref{eq:J}, and define the one-dimensional parametric submodel that replaces $\beta$ by $\beta+\tau a$ and takes $F_\tau$ to be the law of $\alpha-\tau a^\T\bar x(\alpha)$ when $\alpha\sim F$. Because $F$ is unrestricted, this submodel lies inside the semiparametric model. Differentiating the marginal log-likelihood $\log\int p_{\alpha-\tau a^\T\bar x(\alpha),\,\beta+\tau a}(y)\,dF(\alpha)$ at $\tau=0$ gives the score
\[
 S_{\mathrm{sub}}(y)=\EE\Biggl[\sum_{i=1}^n a^\T\{x_i-\bar x(\alpha)\}(y_i-p_i)\Biggm| y\Biggr].
\]
Since $a^\T I_{\mathrm{eff}}a$ is bounded above by the Fisher information of any regular one-dimensional submodel, the conditional variance inequality yields
\[
 a^\T I_{\mathrm{eff}}a
 \le\var\{S_{\mathrm{sub}}(y)\}
 \le\EE\Biggl[\var\Biggl(\sum_{i=1}^n a^\T\{x_i-\bar x(\alpha)\}(y_i-p_i)\Biggm|\alpha\Biggr)\Biggr]
 =a^\T\EE(J)a.
\]

\medskip
\noindent\emph{Loss bound.} Let $\lambda$ be the supremum of~\eqref{eq:bound} over the support of $\alpha$. By Theorem~\ref{thm:main}, $a^\T I a\ge(1-\lambda)a^\T J a$ holds for every $\alpha$ in the support. Taking expectations gives
\[
 a^\T\EE(I)a\ge(1-\lambda)a^\T\EE(J)a\ge(1-\lambda)a^\T I_{\mathrm{eff}}a,
\]
which proves the second statement. Finally, $\lambda$ is at most~(ii) because $\psi$ does not depend on $\alpha$.
\end{proof}

\citet{lindsay1983} showed that the lower limit $\EE(I)$ is attained if $\alpha$ has sufficiently many possible values; in a $2\times2$ table, $(n+1)/2$ of them are enough. The upper limit corresponds to a constant $\alpha$. Since the two limits are so close, it makes hardly any difference to the information whether the baseline risks are regarded as constants or as draws from an unknown distribution.

The group sizes have also been fixed so far. In a cross-sectional study of $n$ people, however, both margins of the $2\times2$ table are random, and Fisher's exact test conditions on both. Suppose that a person is exposed with probability $\pi$ and has an event with probability $p_1$ if exposed and $p_0$ if not, and that these probabilities are unknown. \citet{schervish2025} proved that the share of the information about $\beta$ that is lost by conditioning on both margins tends to zero as $n$ increases, for any fixed values of the probabilities, and that it is equal to $1/n$ if $\beta=0$.

\begin{proposition}\label{prop:margins}
If both margins are random, the share of the information about $\beta$ that is lost by conditioning on them satisfies
\[
 \frac{1}{1+(n-1)\psi}\le 1-\frac{I^*}{J^*}\le\frac{\psi}{n-1+\psi},
\]
where $\psi=\exp(|\beta|)$. Both bounds are sharp for every $n\ge2$ and $\psi\ge1$. If one conditions on one margin after the other, in either order, the first step accounts for at least $4\psi/(1+\psi)^2$ of the loss.
\end{proposition}

For fixed $n$ and $\beta\ne0$, let $q=\PP(x_i\ne y_i)$ if $\beta>0$ and $q=\PP(x_i=y_i)$ if $\beta<0$. The share lost approaches the upper bound if and only if $q$ tends to zero, and the lower bound if and only if $q$ tends to one. When exposure and events both become rare, it therefore approaches the upper bound if exposure increases the risk and the lower bound if exposure reduces it.

If $\beta=0$, the whole loss occurs in the first step, although each margin alone is a binomial variable and says nothing about~$\beta$. If the group sizes come first, the reason is that the information about $\beta$ is the value of~\eqref{eq:J} for the expected group sizes, which exceeds the expected value of~\eqref{eq:J}. With 200 people and an odds ratio between $1/2$ and~2, less than 1\% of the information is lost, and at least eight ninths of the loss occurs in the first step. For $\psi_n\ge1$, the share lost tends to zero uniformly over all tables with $\psi\le\psi_n$ if and only if $\psi_n=o(n)$. This is also the condition required in Proposition~\ref{prop:rate} for uniformity over all divisions of $n$ people into two nonempty groups, since the smallest possible value of $n_0n_1$ is $n-1$.

\section{Proof of Theorem~\ref{thm:main}}\label{sec:proof}

The proof compares two people at a time.

\begin{proof}[Proof of Theorem~\ref{thm:main}]
\emph{Main inequality~\eqref{eq:bound}.} Fix any vector $a$ with $a^\T J a>0$, and set $u_i=a^\T x_i$, $\bar u=a^\T\bar x=W^{-1}\sum_{i=1}^n V_i u_i$ and $e_i=y_i-p_i$. The efficient score for $\beta$ in direction $a$ is
\[
 S=\sum_{i=1}^n (u_i-\bar u)e_i,
\]
which satisfies $\EE(S)=0$ and $\var(S)=a^\T J a$. Because
\[
 S-\sum_{i=1}^n u_i y_i = -\bar u T + \sum_{i=1}^n (\bar u-u_i)p_i
\]
is constant given $T$, the conditional information in direction $a$ is
\[
 a^\T I a = \EE\{\var(S\mid T)\} = \var\bigl\{S-\EE(S\mid T)\bigr\}.
\]

For $1\le i<j\le n$, define the pairwise comparison
\[
 h_{ij}=y_i(1-y_j)(1-p_i)p_j-(1-y_i)y_j p_i(1-p_j).
\]
Observe that $h_{ij}=0$ unless $y_i+y_j=1$. Conditional on $T$ and all outcomes other than $(y_i,y_j)$, on the event $\{y_i+y_j=1\}$ the pair $(y_i,y_j)$ takes the values $(1,0)$ and $(0,1)$ with probabilities proportional to $p_i(1-p_j)$ and $(1-p_i)p_j$, respectively; hence $\EE(h_{ij}\mid T)=0$. Substituting $y_i=p_i+e_i$ and $y_j=p_j+e_j$ yields
\[
 h_{ij}=V_j e_i-V_i e_j+(p_i-p_j)e_i e_j.
\]

Now set $G=\sum_{1\le i<j\le n}(u_i-u_j)h_{ij}$. Since
\[
 \sum_{1\le i<j\le n}(u_i-u_j)(V_j e_i-V_i e_j)
 =\sum_{i=1}^n e_i\sum_{j=1}^n V_j(u_i-u_j)
 =W\sum_{i=1}^n (u_i-\bar u)e_i=WS,
\]
it follows that
\[
 G=WS+R,\qquad R=\sum_{1\le i<j\le n}(u_i-u_j)(p_i-p_j)e_i e_j.
\]
Because $e_1,\ldots,e_n$ are independent with mean zero and $\var(e_i)=V_i$, the products $\{e_i e_j:i<j\}$ are pairwise uncorrelated, uncorrelated with $e_1,\ldots,e_n$, and satisfy $\var(e_i e_j)=V_i V_j$. Hence $\cov(S,R)=0$, $\cov(G,S)=W\,\var(S)$, and
\begin{align*}
 \var(R)
 &=\sum_{1\le i<j\le n}(u_i-u_j)^2(p_i-p_j)^2 V_i V_j \\
 &\le\Delta^2\sum_{1\le i<j\le n}(u_i-u_j)^2 V_i V_j
  =\Delta^2 W\sum_{i=1}^n V_i(u_i-\bar u)^2
  =\Delta^2 W\,\var(S).
\end{align*}
Consequently, $\var(G)=W^2\var(S)+\var(R)\le W(W+\Delta^2)\var(S)$. Moreover, $\EE(G\mid T)=0$ implies $\cov\{G,\EE(S\mid T)\}=0$. Applying the Cauchy--Schwarz inequality gives
\[
 W^2\{\var(S)\}^2
 =\bigl[\cov\bigl\{G,\,S-\EE(S\mid T)\bigr\}\bigr]^2
 \le\var(G)\,a^\T I a
 \le W(W+\Delta^2)\,\var(S)\,a^\T I a.
\]
Dividing both sides by $W(W+\Delta^2)\var(S)$ yields $a^\T I a\ge \{W/(W+\Delta^2)\}a^\T J a$, so the share of information lost is at most $\Delta^2/(W+\Delta^2)$.

\medskip
\noindent\emph{Equality when $n=2$.} When $n=2$, $|p_1-p_2|=\Delta$ and both $G=(u_1-u_2)h_{12}$ and $S-\EE(S\mid T)$ vanish unless $T=1$. On the event $\{T=1\}$ each takes two values with conditional mean zero, so $G$ and $S-\EE(S\mid T)$ are scalar multiples of one another, turning both inequalities above into equalities.

\medskip
\noindent\emph{Proof of~(i).} Let $M=\max_i p_i$. Then $\Delta\le M$ and $W\ge M(1-M)$, so
\[
 \frac{\Delta^2}{W+\Delta^2}\le\frac{M^2}{M(1-M)+M^2}=M.
\]

\medskip
\noindent\emph{Proof of~(ii).} Choose an index $i^*\in\arg\min_i V_i$. Because $p\mapsto p(1-p)$ is concave, $i^*$ attains either $\min_i p_i$ or $\max_i p_i$. Write $\omega=p_{i^*}/(1-p_{i^*})$ for its odds; the odds at the opposite extreme are $\rho\omega$, where $\rho\in\{\psi,\psi^{-1}\}$. Then
\[
 V_{i^*}=\frac{\omega}{(1+\omega)^2},\qquad
 \Delta=\left|\frac{\rho\omega}{1+\rho\omega}-\frac{\omega}{1+\omega}\right|=\frac{|\rho-1|\omega}{(1+\omega)(1+\rho\omega)}.
\]
By the arithmetic--geometric mean inequality, $(1+\rho\omega)^2\ge 4\rho\omega$, so
\[
 \frac{\Delta^2}{V_{i^*}}=\frac{(\rho-1)^2\omega}{(1+\rho\omega)^2}\le\frac{(\rho-1)^2}{4\rho}=c.
\]
Since $W\ge n V_{i^*}$, this implies $\Delta^2\le c V_{i^*}\le cW/n$, and therefore $\Delta^2/(W+\Delta^2)\le c/(n+c)$.
\end{proof}

In a $2\times2$ table, $G$ is proportional to the estimating function of \citet{mantel1959}, which \citet{liang1987} extended to several covariates.

\section{Studies without events}\label{sec:studies}

In a meta-analysis the strata are the studies. Table~\ref{tab:loss} compares the share of studies without events with the share of the information that is lost by conditioning, and the two move in opposite directions. With 100 patients in each group and a control risk of 0.1\%, three quarters of the studies have no events, but less than two millionths of the information is lost.

If events are rare, the numbers of events are nearly Poisson variables, for which conditioning on the total loses nothing \citep{lindsay1983,zhu1994,bohning2021}. All information then lies in how the events are divided between the treated and the control group, and a study without events has nothing to add.

\begin{table}[htbp]
\centering
\caption{Percentage of strata without events and percentage of the information lost by conditioning, for an odds ratio of two}
\label{tab:loss}
\vspace{4pt}
\begin{tabular}{lcccccc}
\toprule
 & \multicolumn{2}{c}{Matched pairs} & \multicolumn{2}{c}{10 in each group} & \multicolumn{2}{c}{100 in each group} \\
\cmidrule(lr){2-3}\cmidrule(lr){4-5}\cmidrule(lr){6-7}
Control risk & No events & Lost & No events & Lost & No events & Lost \\
\midrule
0.1\% & 99.7 & 0.033 & 97.0 & 0.0016 & 74.1 & 0.00015 \\
1\% & 97.0 & 0.33\phantom{0} & 74.0 & 0.016\phantom{0} & \phantom{0}5.0 & 0.0015\phantom{0} \\
5\% & 86.0 & 1.5\phantom{00} & 22.0 & 0.074\phantom{0} & \phantom{0}0.0 & 0.0071\phantom{0} \\
20\% & 53.3 & 4.4\phantom{00} & \phantom{0}0.2 & 0.24\phantom{00} & \phantom{0}0.0 & 0.023\phantom{00} \\
40\% & 25.7 & 5.7\phantom{00} & \phantom{0}0.0 & 0.32\phantom{00} & \phantom{0}0.0 & 0.030\phantom{00} \\
\midrule
Theorem~\ref{thm:main}(ii) & & 5.9\phantom{00} & & 0.62\phantom{00} & & 0.062\phantom{00} \\
\bottomrule
\end{tabular}
\end{table}

For rosiglitazone there were 39 cardiovascular deaths among the treated patients and 22 among the controls, and the conditional maximum likelihood estimate of the odds ratio is 1.66. At this value, conditioning loses at most 0.14\% of the information in the 48 trials, whatever their baseline risks, and for any odds ratio between $1/3$ and 3 it loses at most 0.7\%. Maximum likelihood with a separate baseline risk for each study does not use the 25 trials either. The likelihood of a study without events can be made arbitrarily close to one, for every $\beta$, by a small enough value of $\alpha$, so that its profile likelihood is constant.

More can be learned from studies without events only by making assumptions about the baseline risks. Suppose first that these risks are known. The expected number of events then depends on $\beta$ alone, so that the number of events is informative. The loss defined by \citet[equation~16]{xie2018} is the loss that arises in this case. If the odds ratio is one and the two groups have the same size, conditioning loses half of the information when the baseline risk is known and nothing when it is unknown.

Another possibility is to assume that the baseline risks come from a common distribution, as in the beta-binomial regression recommended by \citet{kuss2015}. The numbers of events in different studies can then be compared with each other. If the treatment is harmful, studies that treat a larger share of their patients tend to have more events than other studies of the same size, and a study without events contributes to this comparison. As in the recovery of interblock information \citep{yates1940}, comparisons between studies are not protected by randomization.

Suppose now that~\eqref{eq:model} holds and that the baseline risks come from a common distribution of unknown form. What matters then is not how unequal the two groups are within each study, but how much the ratio of their sizes varies between studies. If all studies have the same group sizes, the comparison says nothing about $\beta$, and by Proposition~\ref{prop:random} the numbers of events add at most a fraction $c/n$ to the information that remains after conditioning, with $c$ as in Theorem~\ref{thm:main}(ii). If the ratio varies, they can add much more. Suppose that each study has 204 patients, that the odds ratio is two, that the median control risk is 0.2\%, and that the logits of the control risks are normal with standard deviation 0.5. If this distribution is left unspecified in the analysis, the gain is at most 0.06\% when all studies have three times as many treated patients as controls, but 25\% when half of the studies have this ratio and the other half the reverse. With ratios of $2{:}1$ and $1{:}2$ it is 9\%.

This explains a finding of \citet{fan2026}, that studies without events may matter if their two groups have unequal sizes. In the simulations that show this, the groups were unequal in some studies and equal in the others, so that the ratio varied. In the example of \citet{kuss2015}, 35 of 60 trials had no events. The two groups had nearly the same size in most of the trials, and adding the 35 trials changed the estimated relative risk only from 0.53 to 0.51.

Studies without events can therefore be left out when a common odds ratio is estimated and nothing is assumed about the baseline risks. If an estimate becomes noticeably more precise when they are added, the gain comes from such an assumption or from a continuity correction, and this should be reported with the result.

\appendix
\numberwithin{equation}{section}
\renewcommand{\theHequation}{\thesection.\arabic{equation}}

\section{Proofs of Propositions~\ref{prop:rate} and~\ref{prop:margins}}\label{app:proofs}

\begin{proof}[Proof of Proposition~\ref{prop:rate}]
\emph{Lower bound.} If $p_0=p_1$, both sides are zero. Assume by symmetry that $p_0<p_1$, so that $\Delta=p_1-p_0>0$. Let $v_j=p_j(1-p_j)$ and $W_j=n_j v_j$ for $j\in\{0,1\}$, so that $W=W_0+W_1$ and $w(1-w)=W_0 W_1/W^2$. Set $e_i=y_i-p_i$, and let $D_j$ denote the sum of $e_i$ over group $j$. Then $T-\EE(T)=D_0+D_1$, the efficient score for $\beta$ is
\[
 S=\frac{W_0 D_1-W_1 D_0}{W},
\]
and its variance is $J=W_0 W_1/W=w(1-w)W$. Inverting these two linear relations gives
\[
 D_0=\frac{W_0}{W}\{T-\EE(T)\}-S,\qquad D_1=\frac{W_1}{W}\{T-\EE(T)\}+S.
\]

Define $P=\sum_{1\le i<k\le n}e_i e_k$ and $F=P-\Delta S$. Because $e_i^2=V_i+(1-2p_i)e_i$ for each binary outcome $y_i$,
\begin{align*}
 \sum_{i=1}^n e_i^2
 &=W+(1-2p_0)D_0+(1-2p_1)D_1 \\
 &=W+\frac{(1-2p_0)W_0+(1-2p_1)W_1}{W}\{T-\EE(T)\}-2\Delta S,
\end{align*}
using $(1-2p_1)-(1-2p_0)=-2\Delta$. Substituting this into $2P=\{T-\EE(T)\}^2-\sum_{i=1}^n e_i^2$ yields
\[
 2F=2(P-\Delta S)=\{T-\EE(T)\}^2-W-\frac{(1-2p_0)W_0+(1-2p_1)W_1}{W}\{T-\EE(T)\},
\]
showing that $F$ is a function of $T$ alone.

By independence of $e_1,\ldots,e_n$, the pairwise products $\{e_i e_k:i<k\}$ are mutually uncorrelated and uncorrelated with $S$, so $\cov(S,P)=0$ and
\[
 \cov(S,F)=-\Delta\,\var(S)=-\Delta J,\qquad
 \var(P)=\sum_{1\le i<k\le n}V_i V_k=\frac{1}{2}\Biggl(W^2-\sum_{i=1}^n V_i^2\Biggr)\le\frac{W^2}{2}.
\]
Hence $\var(F)=\var(P)+\Delta^2 J\le W^2/2+\Delta^2 J$. Since $F$ is measurable with respect to $T$, the Cauchy--Schwarz inequality gives
\[
 J-I=\var\{\EE(S\mid T)\}
 \ge\frac{\{\cov(S,F)\}^2}{\var(F)}
 \ge\frac{\Delta^2 J^2}{W^2/2+\Delta^2 J}
 =\frac{2w(1-w)\Delta^2}{W+2w(1-w)\Delta^2}\,J.
\]
Because $2w(1-w)\le 1/2<1$, the denominator is at most $W+\Delta^2$, which proves the lower bound
\[
 1-\frac{I}{J}\ge 2w(1-w)\,\frac{\Delta^2}{W+\Delta^2}.
\]

\medskip
\noindent\emph{Uniform convergence criterion.} For sufficiency, note that $W=W_0+W_1\ge 2(W_0 W_1)^{1/2}=2(n_0 n_1 v_0 v_1)^{1/2}$. Moreover, since $\Delta=p_0(1-p_1)(\psi-1)$ and $v_0 v_1=\{p_0(1-p_1)\}^2\psi$,
\[
 \Delta^2=\frac{(\psi-1)^2}{\psi}\,v_0 v_1=4c v_0 v_1\le \psi v_0 v_1.
\]
Using $\Delta\le 1$, it follows that $\Delta^2\le \Delta\le(\psi v_0 v_1)^{1/2}$, and therefore
\[
 \frac{\Delta^2}{W+\Delta^2}\le\frac{\Delta^2}{W}\le\frac{(\psi v_0 v_1)^{1/2}}{2(n_0 n_1 v_0 v_1)^{1/2}}=\frac{1}{2}\left(\frac{\psi}{n_0 n_1}\right)^{1/2}.
\]
Hence $\psi_n=o(n_0 n_1)$ implies that~\eqref{eq:bound}, and thus $1-I/J$, tends to zero uniformly over all risks with $\psi\le\psi_n$.

For necessity, suppose that $\psi_n=o(n_0 n_1)$ fails. Then there exists $r>0$ such that $\psi_n\ge r^2 n_0 n_1$ along a subsequence with $n=n_0+n_1\to\infty$. Along this subsequence, choose the group odds to be $p_0/(1-p_0)=1/(r n_0)$ and $p_1/(1-p_1)=r n_1$, so that $\psi=r^2 n_0 n_1\le\psi_n$,
\[
 p_0=\frac{1}{1+r n_0},\qquad p_1=\frac{r n_1}{1+r n_1},
\]
and
\[
 W_0=\frac{1}{r}\left(\frac{r n_0}{1+r n_0}\right)^2,\qquad W_1=\frac{1}{r}\left(\frac{r n_1}{1+r n_1}\right)^2.
\]
Because $n_0,n_1\ge 1$, both $W_0$ and $W_1$ lie in $[r/(1+r)^2,\,1/r)$, so $W=W_0+W_1<2/r$ is bounded above and $w(1-w)$ is bounded strictly away from zero. Furthermore, since $\max(n_0,n_1)\to\infty$ and $\min(n_0,n_1)\ge 1$,
\[
 \liminf\Delta=\liminf\left(1-\frac{1}{1+r n_1}-\frac{1}{1+r n_0}\right)\ge 1-\frac{1}{1+r}=\frac{r}{1+r}>0.
\]
By the lower bound proved above, $1-I/J$ does not tend to zero along this subsequence.
\end{proof}

\begin{proof}[Proof of Proposition~\ref{prop:margins}]
By symmetry, assume without loss of generality that $p_0\le p_1$, so that $\psi=\{p_1(1-p_0)\}/\{p_0(1-p_1)\}\ge1$ and $q=\PP(x_i\ne y_i)=(1-\pi)p_0+\pi(1-p_1)$. Let $\Delta=p_1-p_0$, $v_j=p_j(1-p_j)$ ($j=0,1$), $\bar v=(1-\pi)v_0+\pi v_1$, and let $K=\sum_{i=1}^n x_i\sim\mathrm{Binomial}(n,\pi)$ be the number of exposed people.

\medskip
\noindent\emph{Information quantities.} Because the likelihood factors into a marginal $\mathrm{Binomial}(n,\pi)$ factor and the conditional logistic model~\eqref{eq:model} given $x$, the score for $\pi$ is orthogonal to the scores for $(\alpha,\beta)$. Eliminating $\alpha$ gives the unconditional information about $\beta$,
\[
 J^*=n\pi v_1-\frac{(n\pi v_1)^2}{n\bar v}=\frac{n\pi(1-\pi)v_0 v_1}{\bar v}.
\]
Given $K$, the variance of $T$ is $W_K=(n-K)v_0+K v_1$, and~\eqref{eq:J} reduces to $J_K=K(n-K)v_0 v_1/W_K$. The information $I^*$ remaining given both margins is $\EE(I_K)$, where $I_K$ denotes~\eqref{eq:I} evaluated at $K$ exposed people.

\medskip
\noindent\emph{Moment inequality.} Let $Z$ be either $(K-n\pi)^2$ or $K(n-K)$. Exact binomial moments give $\EE(KZ)=\{1+(n-2)\pi\}\EE(Z)$, so that
\[
 \EE(W_K Z)=\bar W\,\EE(Z),\qquad \bar W:=(n-2)\bar v+v_0+v_1.
\]
By the Cauchy--Schwarz inequality, for every $t\ge0$,
\begin{equation}\label{eq:weights}
 \EE\!\left(\frac{Z}{W_K+t}\right)
 \ge\frac{\{\EE(Z)\}^2}{\EE\{(W_K+t)Z\}}
 =\frac{\EE(Z)}{\bar W+t}.
\end{equation}

\medskip
\noindent\emph{Bounds on $1-\EE(J_K)/J^*$ and $1-I^*/J^*$.} Because $J_K=Kv_1-K^2v_1^2/W_K$, $\EE(K)=n\pi$, $\EE(W_K)=n\bar v$ and $K\bar v-\pi W_K=(K-n\pi)v_0$, applying~\eqref{eq:weights} with $t=0$ yields
\begin{align*}
 J^*-\EE(J_K)
 &=\EE\Biggl\{W_K\left(\frac{Kv_1}{W_K}-\frac{\pi v_1}{\bar v}\right)^2\Biggr\}
  =\frac{v_0^2v_1^2}{\bar v^2}\,\EE\!\left\{\frac{(K-n\pi)^2}{W_K}\right\} \\
 &\ge\frac{v_0^2v_1^2}{\bar v^2}\,\frac{n\pi(1-\pi)}{\bar W}
  =\frac{v_0v_1}{\bar v\bar W}\,J^*.
\end{align*}
Applying Theorem~\ref{thm:main} conditionally on $K$ (noting that $I_K=J_K=0$ when $K\in\{0,n\}$) and then~\eqref{eq:weights} with $t=\Delta^2$ gives
\begin{align*}
 I^*=\EE(I_K)
 &\ge\EE\!\left(\frac{W_K}{W_K+\Delta^2}\,J_K\right)
  =v_0v_1\,\EE\!\left\{\frac{K(n-K)}{W_K+\Delta^2}\right\} \\
 &\ge\frac{n(n-1)\pi(1-\pi)v_0v_1}{\bar W+\Delta^2}
  =\frac{(n-1)\bar v}{\bar W+\Delta^2}\,J^*.
\end{align*}

\medskip
\noindent\emph{Reparameterization and sharpness.} Set $s=p_0(1-p_1)>0$, $f=1+(\psi-1)q$ and $g=1+\psi-f=\psi-(\psi-1)q$. Direct calculation gives $\bar v=fs$, $v_0v_1=\psi s^2$ and
\[
 v_0+v_1+\Delta^2=p_0(1-p_1)+p_1(1-p_0)=(1+\psi)s=(f+g)s,
\]
so $\bar W+\Delta^2=\{(n-1)f+g\}s$. Since $\bar W\le\bar W+\Delta^2$ and $I^*\le\EE(J_K)$,
\begin{equation}\label{eq:margins}
 \frac{\psi}{f\{(n-1)f+g\}}
 \le 1-\frac{\EE(J_K)}{J^*}
 \le 1-\frac{I^*}{J^*}
 \le\frac{g}{(n-1)f+g}.
\end{equation}
Both outer expressions equal $\psi/(n-1+\psi)$ at $q=0$ (where $f=1$, $g=\psi$) and $1/\{1+(n-1)\psi\}$ at $q=1$ (where $f=\psi$, $g=1$). When $\psi>1$, $f$ increases strictly in $q$, $g$ decreases strictly in $q$, and $(n-1)f+g=(n-2)f+1+\psi$ is non-decreasing in $q$ for every $n\ge2$; thus both outer expressions decrease strictly on $q\in[0,1]$. This establishes the two bounds and shows that the upper and lower bounds are approached if and only if $q\to0$ and $q\to1$, respectively. Letting $p_0\to0$ (so $p_1\to0$) with $\pi\to0$ sends $q\to0$, while letting $p_0\to0$ with $\pi\to1$ sends $q\to1$, so both bounds are sharp for every $n\ge2$ and $\psi\ge1$.

\medskip
\noindent\emph{Sequential conditioning.} By~\eqref{eq:margins}, when conditioning on the group sizes first,
\[
 \frac{J^*-\EE(J_K)}{J^*-I^*}\ge\frac{\psi}{fg}\ge\frac{4\psi}{(1+\psi)^2},
\]
since $f+g=1+\psi$ implies $fg\le(1+\psi)^2/4$. Interchanging exposure $x_i$ and event $y_i$ leaves $J^*$, $I^*$, $\psi$ and $q$ unchanged, so the same lower bound holds when conditioning on the number of events first.
\end{proof}

\bibliographystyle{plainnat}
\bibliography{references}
\end{document}